\documentclass[conference]{IEEEtran}
\IEEEoverridecommandlockouts

\usepackage{amsmath,amssymb}
\usepackage{booktabs}
\usepackage[noadjust]{cite}
\usepackage{graphicx}
\usepackage{multirow}
\usepackage{tabularx}
\usepackage[hidelinks]{hyperref}

\title{LACT: A Leakage-Audited Cloud Log Triage Protocol for UAV State-Estimation Anomaly and Reliability Logs}

\author{
\IEEEauthorblockN{\parbox{0.98\textwidth}{\centering
Junhao Wei$^{1}$, Yifu Zhao$^{1}$, Haochen Li$^{1}$, Yanxiao Li$^{1}$, Dexing Yao$^{1}$,
Baili Lu$^{1}$,\\
Ngai Cheong$^{1}$,~\IEEEmembership{Senior Member, IEEE},
Sio-Kei Im$^{2}$,~\IEEEmembership{Senior Member, IEEE},\\
Xu Yang$^{1}$,~\IEEEmembership{Member, IEEE}, and
Yapeng Wang$^{1,*}$,~\IEEEmembership{Member, IEEE}}}
\IEEEauthorblockA{$^{1}$Faculty of Applied Sciences, Macao Polytechnic University, Macao 999078, China\\
$^{2}$Macao Polytechnic University, Macao 999078, China\\
$^{*}$Corresponding author: Yapeng Wang (yapengwang@mpu.edu.mo)}
\thanks{This work is supported by the grant from Macao Polytechnic University (RP/FCA-06/2026) and the Macao Science and Technology Development Fund (FDCT-MOST: 0018/2025/AMJ).}
}

\begin{document}
\maketitle

\begin{abstract}
Cloud services increasingly collect and prioritize unmanned aerial vehicle (UAV) telemetry for fleet maintenance, mission assurance, and incident response.
Window-level benchmarks can overestimate deployment performance when neighboring windows or complete flight logs cross evaluation splits.
This paper presents LACT, a leakage-audited protocol that evaluates an auditable temporal-statistical scorer under strict log-disjoint splits and converts window scores into cloud-side flight-log rankings.
In a historical local cache, all 1,238 available log identifiers occur in every partition; using the same compact LightGBM model, AUPRC falls from 0.6822 on this leaked split to 0.5027 after strict resplitting.
Across five strict splits, LACT reaches $0.6592\pm0.0851$ window AUPRC and remains statistically comparable to the strongest evaluated tree control.
Top-tail aggregation reaches $0.8020\pm0.1058$ log AUPRC and recovers $0.6340\pm0.0818$ of anomalous logs within a 20\% review budget, a $3.15\times$ lift over random review.
Five replays of 209 held-out logs from a UAV-mounted Jetson Orin NX preserve the offline review set while reducing p95 payload from 11.23 to 1.87~MB and p95 LAN latency from 3.38 to 0.84~seconds.
A separate trace-driven simulation estimates 0.93~seconds p95 latency at 240 logs/minute with four workers; this estimate is not a production service-level agreement.
The open-source reproducibility package is available at \url{https://github.com/gjstgbcvbcv/LACT}.
\end{abstract}

\begin{IEEEkeywords}
UAV security, reliability triage, cloud security, anomaly detection, time-series telemetry, leakage audit
\end{IEEEkeywords}

\section{Introduction}
UAV fleets increasingly operate as connected cyber-physical platforms that upload flight logs, estimator states, health signals, and sensor streams to ground stations or cloud services.
These services support maintenance, mission assurance, fleet analytics, and incident response.
This creates a cloud-security and reliability problem: the cloud must identify a small number of risky flight logs among many normal logs, under distribution shift across vehicles, missions, sensor configurations, and environments.
For a security operator, the practical question is often not only whether a single 96-step telemetry window is anomalous, but which flight logs should be inspected first under a limited review budget.

Real UAV state-estimation anomalies are sparse and temporally contextual.
UAV-SEAD provides a timely public benchmark with real PX4 flight logs and non-synthetic state-estimation anomaly labels~\cite{kabaoglu2026uavsead}.
Deterministic feature extraction plus boosted trees can be easier to reproduce, audit, and run in cloud pipelines than large reconstruction or sequence models.
This implementation choice improves auditability, but it does not by itself establish a new research contribution.

Why should a cloud service trust a telemetry detector if train and test windows can come from the same flight log?
What operational value remains after this leakage channel is removed?
LACT answers these questions by auditing a local UAV-SEAD fixed-cache evaluation, rebuilding strict log-disjoint splits, and testing whether window scores can still support cloud-side flight-log triage.
An earlier local fixed split contains the same 1,238 available log identifiers in train, validation, and test partitions, with all 1,238 also in the three-way intersection, which makes that cache unsuitable as a main protocol.
When we construct strict log-disjoint splits, performance drops and varies substantially across held-out log sets.
The operational result is more robust: aggregating window scores into log-level risk rankings yields useful AUPRC and top-$k$ review lift under strict evaluation.

The contributions are:
\begin{enumerate}
\item A provenance-scoped audit quantifies how log overlap changes performance by comparing leaked and strict splits with the same cache, features, and audit model.
\item Five strict log-disjoint splits evaluate tree, neural, and raw-sequence controls together with feature, length, subtype, and statistical-uncertainty audits.
\item Log-level aggregation converts window scores into a budget-aware review queue evaluated by AUPRC, false alarms, top-$k$ recall, precision, and lift.
\item A UAV-mounted Jetson replay and trace-driven queue model connect the evaluation protocol to authenticated edge-to-cloud payload, latency, utilization, and capacity measurements.
\item The released package provides split manifests, provenance digests, saved summaries, analysis scripts, deployment replay, and figure regeneration.
\end{enumerate}

\section{Related Work}
UAV anomaly detection has historically relied on simulated faults, small flight traces, or domain-specific fault datasets.
ALFA provides real fixed-wing fault logs and is widely used for UAV fault detection research~\cite{keipour2019alfa}.
UAV-SEAD expands this direction with 1,396 real PX4 flight logs, more than 52 hours of flight time, multiple sensor configurations, and state-estimation anomaly categories~\cite{kabaoglu2026uavsead}.
We use UAV-SEAD because its real UAV logs contain sparse anomalies embedded in long telemetry streams, which directly matches cloud-based flight-log inspection.
Complementary UAV security research studies communication-level intrusion detection, synthetic swarm-network traces, and broader UAV intrusion-detection design~\cite{vuong2024effective}\cite{mishra2026uavcas}\cite{khanfor2026survey}.
These tasks differ from state-estimation triage because their positive classes represent network attacks rather than mixed security and reliability anomalies.

Recent multivariate time-series anomaly detection methods model association discrepancy, stochastic recurrent dynamics, graph attention across sensors, channel frequency structure, recurrent dynamics, or causal dependencies~\cite{xu2022anomalytransformer}\cite{su2019omnianomaly}\cite{deng2021mtadgat}\cite{wu2024catch}\cite{faber2025xlstmad}\cite{liu2025gcad}.
Sequence classifiers such as TCNs and Inception-style temporal convolutional networks are also strong references for supervised time-series tasks~\cite{bai2018tcn}\cite{ismailfawaz2020inceptiontime}.
Recent UAV telemetry work further shows that deterministic temporal-statistical descriptors remain competitive under leave-log-out evaluation~\cite{wei2026aerotsboost}.
These methods are useful references, but real UAV telemetry benchmarks can favor simple, auditable representations when labels are sparse, logs differ in channel availability, and the cloud system needs reproducible scoring artifacts.
LACT consequently treats detection as one auditable component of a broader cloud-triage protocol.

Cloud and edge anomaly detection systems must balance computation, privacy, and deployment shift.
Federated multivariate time-series anomaly detection addresses privacy-preserving model training across sites~\cite{zhang2021federated}\cite{zhu2022fedexdnn}\cite{nosrati2026flmtsad}.
LACT studies a complementary setting: UAV logs or derived window features are available to a cloud-side security service, and the central task is leakage-audited triage and review prioritization.
This setting spans AI-enabled security, embedded and ubiquitous systems, edge computing, and time-series anomaly detection.

Cloud log anomaly systems such as DeepLog and Drain show that operational security workflows need structured logs, reproducible parsing, and alertable scores rather than only offline accuracy~\cite{du2017deeplog}\cite{he2017drain}.
For temporal telemetry, the analogous risk is group leakage: windows from the same physical run can share route, vehicle, sensor, and environment signatures across train and test.
Group-aware validation is therefore a first-order evaluation design choice, not a cosmetic split detail~\cite{roberts2017crossvalidation}.

\section{Problem and Deployment Model}
Let a flight log be indexed by group $g$ and let $X_{g,i}\in\mathbb{R}^{T\times C}$ be the $i$th telemetry window from that log.
In our UAV-SEAD cache, $T=96$ and $C=87$.
Each window has a binary label $y_{g,i}\in\{0,1\}$, where 1 denotes a state-estimation anomaly window.
The cloud receives windows or precomputed window features from many logs, assigns a window-level anomaly score $s_{g,i}\in[0,1]$, and aggregates these scores into a log-level risk score $S_g$ used to rank flight logs for security or reliability review.

\subsection{Threat and Trust Model}
LACT treats state-estimation anomalies as security-relevant telemetry events, not as proof of malicious compromise.
The positive class may include cyber-induced estimator degradation, sensor spoofing side effects, hardware faults, environmental interference, or non-malicious estimator failures.
The defended asset is the cloud-side review budget for a UAV fleet: given authenticated uploaded logs or edge-extracted features, the cloud should rank logs that deserve incident-response, maintenance, or forensic attention.
We assume the cloud scoring service, split manifest store, and artifact registry are trusted; the edge uploader is authenticated; and the attacker or fault process can perturb UAV telemetry before logging but cannot rewrite cloud-side labels, split manifests, or stored experiment artifacts.
Out of scope are cryptographic attestation, root-cause attribution, attack-type classification, and proving whether a flagged anomaly is malicious rather than a reliability fault.
This narrower threat model is intentional: LACT is a cloud triage and evaluation-leakage control protocol for UAV anomaly logs.

\subsection{Leakage-Audited Evaluation}
The main deployment constraint is log disjointness.
If windows from the same flight log appear in both training and testing, a detector can benefit from log-specific dynamics, sensor availability, route structure, and repeated local anomalies.
This may be acceptable for within-log interpolation studies, but it is not a strong claim for fleet deployment on unseen logs.
Our strict protocol therefore enforces:
\begin{equation}
\mathcal{G}_{train}\cap\mathcal{G}_{val}=
\mathcal{G}_{train}\cap\mathcal{G}_{test}=
\mathcal{G}_{val}\cap\mathcal{G}_{test}=\emptyset,
\end{equation}
where $\mathcal{G}$ denotes the set of flight-log groups in a split.
We use stratified group splitting by log-level anomaly status and repeat the protocol over five random seeds.
No test labels are used for normalization, threshold selection, aggregation-family selection, or model selection.
The only role of test labels is final metric computation.

\subsection{Cloud Triage Objective}
Window-level metrics are necessary but insufficient for cloud operations.
A fleet operator usually reviews logs, not isolated windows.
For each held-out log $g$, LACT aggregates all window scores in that log:
\begin{equation}
S_g = A(\{s_{g,i}\}_{i=1}^{n_g}),
\end{equation}
where $A$ is one of max, mean, 95th percentile, top-5\% mean, or top-10\% mean.
The log label is positive if any window in the log is positive.
We report log-level AUPRC, AUROC, F1, false alarms per normal log, and budgeted review metrics.
At review budget $b$, the cloud flags the top $b\%$ of logs by $S_g$.
Precision, recall, and lift are computed against the held-out positive logs.

\section{LACT Protocol}
\begin{figure*}[t]
\centering
\includegraphics[width=\textwidth]{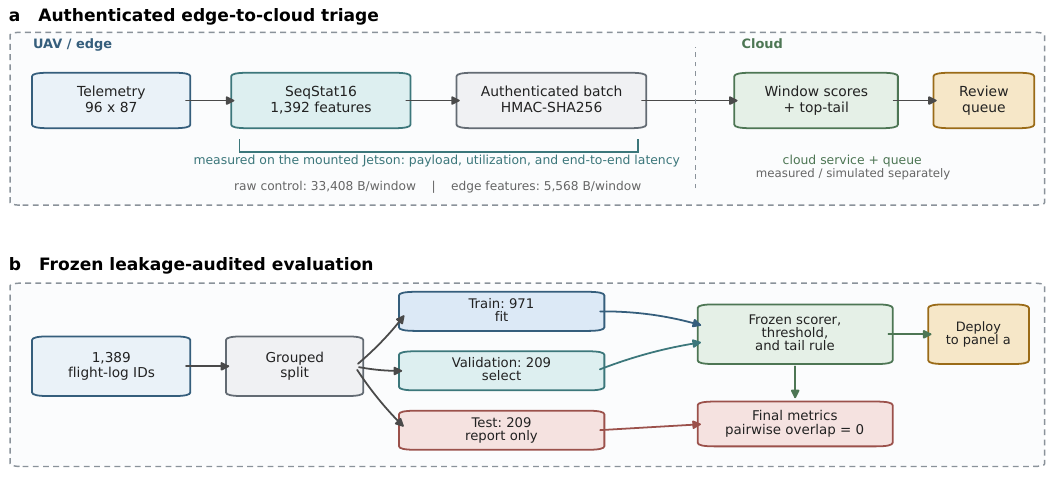}
\caption{LACT evaluation and deployment protocol. (a) The online path extracts SeqStat16 features on the UAV-mounted Jetson, authenticates each batch, scores windows in the cloud, and ranks flight logs for review; raw-window upload is retained as a measured control. (b) The offline path enforces pairwise log disjointness and freezes the scorer, threshold, and aggregation rule before final testing.}
\label{fig:pipeline}
\end{figure*}

LACT couples an auditable temporal-statistical scorer with a cloud-triage protocol.
Its purpose is not to introduce another black-box sequence model, but to make the evaluation and cloud triage behavior explicit.
Fig.~\ref{fig:pipeline} summarizes the workflow.

\subsection{Temporal-Statistical Window Features}
For each channel in a window, the main LACT scorer extracts 16 deterministic descriptors:
mean, standard deviation, minimum, maximum, median, 10th percentile, 90th percentile, first value, last value, endpoint delta, linear slope, mean absolute difference, difference standard deviation, maximum absolute difference, mean energy, and interquantile range.
This gives $87\times16=1392$ features per window.
Missing or non-finite values are replaced before feature extraction.
Each descriptor is computed only from samples inside the current 96-step window; no future windows, neighboring-window labels, log-level labels, or held-out split statistics enter feature extraction.
The main classifier is LightGBM~\cite{ke2017lightgbm} with 320 trees and class imbalance weighting.
The decision threshold is selected on the validation split by best F1 and then applied once to the test split.
This thresholding rule is intentionally simple and identical across the strict log-disjoint baselines.
Tree models use the raw deterministic feature values because their split criteria are scale-insensitive; neural and linear controls fit any normalization only on training windows.

\subsection{Log-Level Aggregation}
For operational triage we use top-tail aggregation rather than only maximum score.
The maximum is sensitive to one noisy window, while the mean can dilute short anomalous intervals.
The top-$q$ mean balances these extremes:
\begin{equation}
S_g^{(q)}=\frac{1}{k}\sum_{j=1}^{k} s_{g,(j)}, \quad
k=\max(1,\lceil q n_g\rceil),
\end{equation}
where $s_{g,(j)}$ are the descending ordered scores in log $g$.
We evaluate $q=5\%$ and $10\%$, compare against max, 95th percentile, and mean aggregation, and fix this candidate family before test reporting.
Validation labels select the operating threshold, and a separate audit selects the aggregation mode by validation log AUPRC per seed.
Because max, top-5\%, and top-10\% aggregation are close in Table~\ref{tab:triage}, we interpret the result as evidence for a robust top-tail family, not for a uniquely optimal 5\% constant or a post-hoc dense grid search.

\section{Experimental Setup}
\subsection{Dataset}
UAV-SEAD contains real PX4 flight logs with normal and anomalous state-estimation behavior~\cite{kabaoglu2026uavsead}.
Our local raw window cache contains 218,537 windows, 87 telemetry channels, and 1,389 usable log groups.
The binary label counts are 202,843 normal windows and 15,694 anomalous windows.
The local group count is slightly lower than the 1,396 logs described by the dataset paper because only logs that produce usable 96-step windows and required metadata are included in this cache.
The seven-log difference is a preprocessing-availability issue rather than a modeling decision made after observing test performance; exact reproduction requires releasing the preprocessing script and any excluded-log manifest.

Table~\ref{tab:audit} summarizes the local cache split audit.
The fixed split in the local cache is not used as a main result because all 1,238 log IDs in that cache appear in train, validation, and test.
The main protocol constructs new log-disjoint splits over the raw sequence cache.
The overlap claim is scoped to the archived historical cache identified by the full SHA-256 digest in the public provenance manifest.
A digest identifies one exact byte sequence; it is not a dataset version, model parameter, or claim about other UAV-SEAD releases.
This cache is a local preprocessing artifact rather than a verified official split, and we are not aware of a published paper that used the identical digest.
Its methodological value is to show why provenance manifests and group-overlap checks should accompany UAV telemetry benchmarks.
For that artifact, train--validation, train--test, validation--test, and the three-way group intersections all contain 1,238 log IDs, so every log identifier appears in all three partitions.
The strict split manifests use 971/209/209 train/validation/test logs and 245/53/53 positive logs for every seed; test positive-window rates still vary from 6.52\% to 9.84\% because logs have different lengths.

\begin{table}[t]
\centering
\caption{UAV-SEAD local cache and split audit.}
\label{tab:audit}
\resizebox{\columnwidth}{!}{%
\begin{tabular}{lccc}
\toprule
Artifact role & Windows & Logs & Split status \\
\midrule
Raw sequence source & 218,537 & 1,389 & Source for five strict splits \\
Historical fixed split & 203,794 & 1,238 & All IDs shared across all partitions \\
SeqStat16 features & 218,537 & 1,389 & Derived under strict manifests \\
\bottomrule
\end{tabular}
}
\end{table}

\subsection{Baselines and Metrics}
We compare the LACT window scorer with SeqStat-XGBoost~\cite{chen2016xgboost}, SeqStat-ExtraTrees~\cite{geurts2006extremely}, and SeqStat-HistGradientBoosting~\cite{friedman2001greedy}\cite{pedregosa2011scikit}.
The comparison also includes FocalMLP-SeqStat using focal loss~\cite{lin2017focal}, raw-sequence TCN and Inception controls~\cite{bai2018tcn}\cite{ismailfawaz2020inceptiontime}, feature-family ablations, and simple count, fraction, and length baselines.
The tree baselines use the same strict log-disjoint split seeds, feature family, and validation-threshold protocol.
XGBoost and ExtraTrees use 160 estimators; HGB and FocalMLP use 50,000 sampled training windows because of their higher local memory/runtime cost.
We report these limits explicitly and do not use HGB or FocalMLP to claim full equal-budget dominance.
Window-level metrics include F1, macro-F1, AUPRC, AUROC, precision, recall, specificity, and balanced accuracy.
Log-level triage metrics include log AUPRC, log AUROC, log F1, false alarms per normal log, and top-$k$ review precision/recall/lift.
For five-seed comparisons we report mean and standard deviation.
We also compute paired seed differences, paired $t$-test $p$ values, and 95\% confidence intervals for LACT minus each reported baseline.

\subsection{Implementation}
All experiments run on a Linux server with kernel 5.15.0, glibc 2.31, and Python 3.11.15.
The machine uses an Intel Xeon E5-2698 v4 processor at 2.20~GHz with 40 logical CPUs and 251~GiB RAM, and no GPU is used for the classical tree experiments.
The experiment pipeline covers feature extraction, model training, triage evaluation, split difficulty summaries, figure generation, and trace-driven queue simulation.
Feature extraction uses NumPy; classifiers use LightGBM, XGBoost, scikit-learn, and PyTorch for the raw-sequence TCN/Inception controls.
Throughput is measured using the saved seed-0 LACT LightGBM model, 30,000 sampled windows, and five repeated timing trials.
The physical edge prototype mounts a Jetson Orin NX 16~GB on the UAV shown in Fig.~\ref{fig:prototype}.
It runs 64-bit Linux 5.10.216-tegra in the 15~W operating mode, with Python 3.8.20, NumPy 1.23.5, and LightGBM 4.6.0 on the AArch64 processor.
The Jetson uses its 2.4~GHz wireless LAN interface to reach the cloud scorer through a local access point, while the x86 cloud host is attached by Ethernet.
For each held-out flight log, a persistent TCP session transmits either the raw $96\times87$ float32 windows or the $1392$-dimensional float32 features extracted on the Jetson.
Each request and response is authenticated with a 128-bit truncated HMAC-SHA256 tag; request identifiers must increase strictly within one persistent connection, and a CRC32 checksum provides an independent corruption check.
This application mechanism provides integrity, source authentication, and connection-local replay rejection.
It does not provide confidentiality or cross-connection freshness and is not presented as a substitute for a production TLS channel with session binding.
The prototype replays all 209 seed-0 test logs containing 30,486 windows for five repetitions after five warm-up logs, while recording payload size, edge extraction, round-trip, cloud decoding, feature extraction, scoring, aggregation, and total latency.
Jetson CPU, GPU, and memory utilization are sampled with the platform telemetry utility; the configured power mode is reported rather than inferring active rail power when the corresponding sensor is unavailable to the unprivileged process.
The trace-driven queue simulation reuses the measured per-window service times and empirical held-out log lengths to model feature-payload and raw-window uploads under different log arrival rates and worker counts.
The implementation writes split-overlap audits, per-window scores, log-triage summaries, paired differences, anomaly-type summaries, threshold-count baselines, log-length audits, raw-sequence metrics, timing records, queue simulation records, and split manifests so that reported tables are regenerated from saved outputs.
Raw caches, generated feature matrices, models, and full score arrays are not bundled with the release due to size and dataset redistribution limits.

\section{Results}
\subsection{Protocol Sensitivity}
\begin{figure*}[t]
\centering
\includegraphics[width=\textwidth]{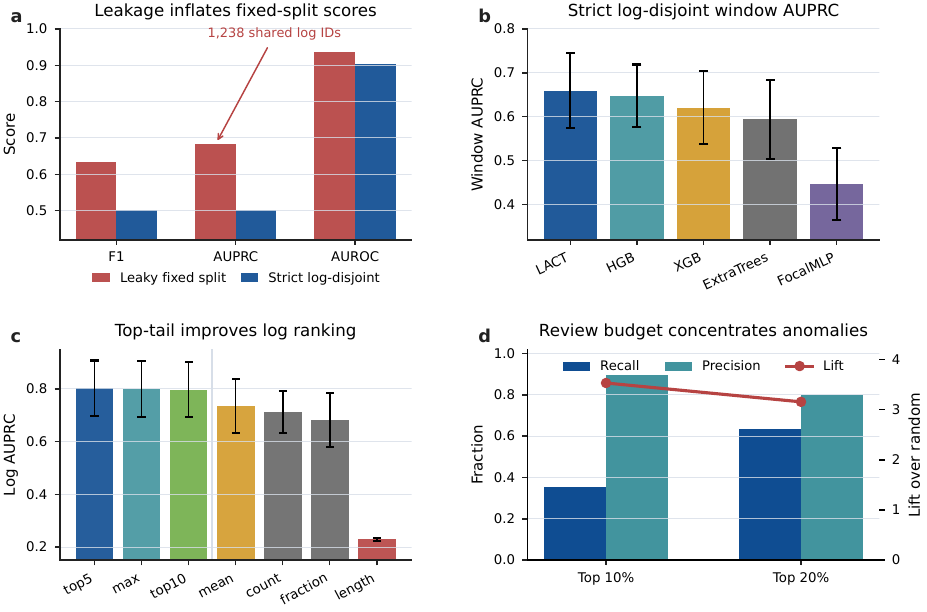}
\caption{Main LACT evidence grid. (a) Direct fixed-cache leakage audit using the same compact audit model. (b) Strict log-disjoint window AUPRC over five seeds. (c) Log-level AUPRC for top-tail aggregation and simple log scores. (d) Budgeted review behavior for LACT top-5\% aggregation. Error bars denote five-seed standard deviation where applicable.}
\label{fig:evidence}
\end{figure*}

Table~\ref{tab:leakgap} shows that protocol choice strongly affects conclusions.
We run a direct leakage-gap audit on the local fixed cache.
Using the same cache, same feature matrix, same seed, and a compact LightGBM-80 audit model, the leaked fixed split obtains 0.6822 test AUPRC and 0.6332 F1 while sharing all 1,238 log IDs across train, validation, and test.
When the same cache is resplit into strict log-disjoint train/validation/test logs, test AUPRC drops to 0.5027 and F1 drops to 0.5027.
The equal four-decimal F1 and AUPRC in the strict audit row are a rounding coincidence: the underlying values are 0.5027467 and 0.5026894.
This audit is not the main benchmark because it uses the older fixed cache, and its claim is limited to artifacts matching that fixed cache and split schema.
It nevertheless directly measures the inflation caused by evaluating windows from already-seen logs.
The main LACT results in the remaining tables use the raw sequence cache and five independently sampled strict log-disjoint splits.
Fig.~\ref{fig:evidence} summarizes the main evidence: leakage inflates fixed-split performance, LACT has the highest mean AUPRC among the evaluated strict baselines, top-tail aggregation improves log ranking, and budgeted review provides useful lift.

\begin{table}[t]
\centering
\caption{Direct leakage-gap audit on the local fixed cache using the same LightGBM-80 model and feature matrix.}
\label{tab:leakgap}
\resizebox{\columnwidth}{!}{%
\begin{tabular}{lcccc}
\toprule
Protocol & Log overlap & F1 & AUPRC & AUROC \\
\midrule
Fixed leaky split & 1,238 all-three & 0.6332 & 0.6822 & 0.9354 \\
Strict log-disjoint resplit & 0 & 0.5027 & 0.5027 & 0.9036 \\
\bottomrule
\end{tabular}
}
\end{table}

\subsection{Strict Log-Disjoint Window Benchmark}
Table~\ref{tab:window} reports the main strict benchmark.
The LACT scorer has the highest five-seed mean F1, AUPRC, and AUROC among the evaluated tree baselines.
The strongest non-LightGBM tree baseline is SeqStat-HGB-160 trained on 50,000 sampled training windows per seed; it reaches $0.6480\pm0.0710$ AUPRC, close to LACT's $0.6592\pm0.0851$.
Against XGBoost and ExtraTrees, LACT has higher AUPRC on all five paired seeds; against HGB, the gap is smaller and should be interpreted as comparable performance with a slight mean advantage.
Raw-sequence TCN and Inception-style temporal CNN controls trained on the original $96\times87$ windows reach about 0.39 AUPRC under the same split protocol and 50,000-window sampled budget.
This shows that our simple sequence controls do not close the gap, but it does not imply that all fully tuned deep time-series models would underperform.
The FocalMLP neural baseline reaches $0.4462\pm0.0823$ AUPRC, indicating that a straightforward neural classifier over the same statistical features is not sufficient either.
Table~\ref{tab:pairedci} makes the uncertainty explicit.
Because only five seeds are available and HGB is compute-capped, we treat these significance tests cautiously and phrase the HGB comparison as comparable, not a decisive win.
We also regard the nominal $p$ values as descriptive: applying a Holm correction across the six AUPRC baseline comparisons leaves ExtraTrees, FocalMLP, TCN, and Inception below 0.05, moves XGBoost to about 0.096, and leaves HGB non-significant.

\begin{table}[t]
\centering
\caption{Strict log-disjoint window-level benchmark over five seeds.}
\label{tab:window}
\resizebox{\columnwidth}{!}{%
\begin{tabular}{lccc}
\toprule
Method & F1 & AUPRC & AUROC \\
\midrule
LACT scorer (SeqStat-LightGBM-320) & $\mathbf{0.6168{\pm}0.0471}$ & $\mathbf{0.6592{\pm}0.0851}$ & $\mathbf{0.9355{\pm}0.0267}$ \\
SeqStat-HGB-160 (50k train) & $0.6043{\pm}0.0520$ & $0.6480{\pm}0.0710$ & $0.9353{\pm}0.0181$ \\
SeqStat-XGBoost-160 & $0.5971{\pm}0.0409$ & $0.6208{\pm}0.0833$ & $0.9274{\pm}0.0245$ \\
SeqStat-ExtraTrees-160 & $0.5626{\pm}0.0631$ & $0.5940{\pm}0.0894$ & $0.9260{\pm}0.0278$ \\
FocalMLP-SeqStat (50k train) & $0.4609{\pm}0.0602$ & $0.4462{\pm}0.0823$ & $0.8635{\pm}0.0326$ \\
RawSeq-TCN-50k & $0.4433{\pm}0.0225$ & $0.3888{\pm}0.0573$ & $0.8541{\pm}0.0209$ \\
RawSeq-Inception-50k & $0.4336{\pm}0.0376$ & $0.3901{\pm}0.0829$ & $0.8645{\pm}0.0236$ \\
\bottomrule
\end{tabular}
}
\end{table}

\begin{table}[t]
\centering
\caption{Paired five-seed AUPRC differences for LACT minus the reported baselines. CI is a 95\% paired $t$ interval over split seeds; $p$ is uncorrected and interpreted with the Holm correction discussed in the text.}
\label{tab:pairedci}
\resizebox{\columnwidth}{!}{%
\begin{tabular}{lcccc}
\toprule
Baseline & Mean diff. & 95\% CI & $p$ & Wins \\
\midrule
SeqStat-HGB-160 (50k) & 0.0113 & $[-0.0240,0.0466]$ & 0.426 & 3/5 \\
SeqStat-XGBoost-160 & 0.0384 & $[0.0006,0.0763]$ & 0.048 & 5/5 \\
SeqStat-ExtraTrees-160 & 0.0653 & $[0.0230,0.1075]$ & 0.013 & 5/5 \\
FocalMLP-SeqStat (50k) & 0.2130 & $[0.0978,0.3282]$ & 0.007 & 5/5 \\
RawSeq-TCN-50k & 0.2704 & $[0.1482,0.3926]$ & 0.004 & 5/5 \\
RawSeq-Inception-50k & 0.2691 & $[0.1438,0.3944]$ & 0.004 & 5/5 \\
\bottomrule
\end{tabular}
}
\end{table}

The raw-sequence controls use 50,000 sampled training windows per seed, focal binary cross-entropy, validation early stopping, and up to 12 epochs.
They are not tuned as exhaustive deep-SOTA submissions and do not replace TranAD-, Transformer-, graph-, or reconstruction-style baselines.
Their role is narrower: they test whether simple supervised sequence learners close the gap under the same log-disjoint protocol and a matched sampled training budget.
As an additional budget check on seed 0, we also trained the same raw-sequence controls on all 150,214 available training windows; full-train TCN reaches 0.4075 AUPRC and full-train Inception reaches 0.3013 AUPRC, still below the seed-0 LACT scorer at 0.6291 AUPRC.

\subsection{Feature-Family Ablation}
Table~\ref{tab:ablation} reports five-seed LightGBM-320 ablations using only one statistical descriptor family at a time.
The complete 16-descriptor representation has the best mean AUPRC, while moments/extrema and energy features remain strong.
Endpoint/slope and pure difference features are weaker, which indicates that LACT's gain is not from a single arbitrary statistic but from combining complementary level, tail, change, and energy evidence.
The all-feature ablation row uses the same LightGBM-320 configuration as Table~\ref{tab:window}; its AUPRC therefore matches the main LACT window result up to rounding.

\begin{table}[t]
\centering
\caption{Feature-family ablation with strict log-disjoint LightGBM-320 over five seeds.}
\label{tab:ablation}
\resizebox{\columnwidth}{!}{%
\begin{tabular}{lccc}
\toprule
Feature group & Features & AUPRC & F1 \\
\midrule
All SeqStat16 & 1392 & $\mathbf{0.6592{\pm}0.0851}$ & $\mathbf{0.6168}$ \\
Moments/extrema & 435 & $0.6537{\pm}0.0979$ & $0.6112$ \\
Quantile/tail & 261 & $0.6286{\pm}0.1021$ & $0.5758$ \\
Energy & 87 & $0.6243{\pm}0.1001$ & $0.6074$ \\
Difference & 261 & $0.6135{\pm}0.0730$ & $0.5548$ \\
Endpoint/slope & 348 & $0.5428{\pm}0.1109$ & $0.5101$ \\
\bottomrule
\end{tabular}
}
\end{table}

\subsection{Cloud Log-Level Triage}
Table~\ref{tab:triage} shows that log-level aggregation produces a stronger operational signal than isolated windows.
For the LACT scorer, top-5\% mean aggregation reaches $0.8020\pm0.1058$ log AUPRC and $0.7124\pm0.0877$ log F1.
Top-10\% mean aggregation is similar, with slightly lower log AUPRC but stable false-alarm behavior.
Compared with the mean-score and threshold-count baselines in Table~\ref{tab:simplelog}, top-tail aggregation gives a stronger full-curve log ranking while preserving useful top-budget recall.
As a test-selection audit, selecting the aggregation mode by validation log AUPRC chooses top-10\% mean for three seeds, p95 for one seed, and max for one seed; the corresponding test AUPRCs are 0.7983, 0.8547, 0.8527, 0.8656, and 0.6160.
This audit supports the use of a frozen top-tail family while showing that the hard seed 4 remains hard under validation-selected aggregation.

\begin{table*}[t]
\centering
\caption{Strict log-disjoint cloud triage over five seeds. FA/normal is false alarms per normal flight log.}
\label{tab:triage}
\footnotesize
\begin{tabular*}{\textwidth}{@{\extracolsep{\fill}}llcccc@{}}
\toprule
Scorer & Aggregation & Log F1 & Log AUPRC & Log AUROC & FA/normal \\
\midrule
LACT & max & $0.7155{\pm}0.0563$ & $0.8005{\pm}0.1070$ & $0.9123{\pm}0.0407$ & $0.1628{\pm}0.0699$ \\
LACT & top5 mean & $0.7124{\pm}0.0877$ & $\mathbf{0.8020{\pm}0.1058}$ & $\mathbf{0.9150{\pm}0.0397}$ & $\mathbf{0.1244{\pm}0.0322}$ \\
LACT & top10 mean & $0.7080{\pm}0.0758$ & $0.7967{\pm}0.1042$ & $0.9132{\pm}0.0379$ & $0.1269{\pm}0.0312$ \\
\bottomrule
\end{tabular*}
\end{table*}

\subsection{Log-Length Confounding and Simple Log Baselines}
Because log labels are positive if any window in the log is anomalous, log length can be a confounder for max and top-tail aggregation.
We therefore audit held-out log lengths and the correlation between log length and log risk score.
Table~\ref{tab:length} reports the five-seed mean of the held-out test logs.
Anomalous logs are shorter than normal logs on average: 127.8 versus 159.3 windows.
For top-5\% mean aggregation, Spearman correlation between log length and risk score is weakly negative for LACT ($-0.1822\pm0.0391$).
This does not prove that length can never matter, but it rejects the simple explanation that LACT's log ranking is driven by longer logs producing larger extreme scores.
Per-seed log-level bootstrap also supports the stability of the ranking signal: LACT top-5\% mean has mean log AUPRC 0.8020 with a mean 95\% bootstrap interval of [0.7041, 0.8899].

\begin{table}[t]
\centering
\caption{Log-length audit on held-out test logs. Length rows are five-seed means for top-5\% aggregation; Spearman rows correlate log length with log risk score.}
\label{tab:length}
\resizebox{\columnwidth}{!}{%
\begin{tabular}{llcccc}
\toprule
Item & Method/label & Median & Mean & P90 & Max / $\rho$ \\
\midrule
Length & Normal logs & 107.3 & 159.3 & 325.0 & 1226.4 \\
Length & Anomalous logs & 95.8 & 127.8 & 250.0 & 685.4 \\
\midrule
Spearman & LACT top5 mean & -- & -- & -- & $-0.1822{\pm}0.0391$ \\
\bottomrule
\end{tabular}
}
\end{table}

We also compare top-tail aggregation with simple log-level baselines derived from the validation-selected window threshold.
The \textit{count} baseline ranks logs by the number of windows whose score exceeds the validation threshold, and \textit{fraction} divides this count by log length.
Table~\ref{tab:simplelog} shows that these baselines are useful but weaker than top-tail risk aggregation.
For LACT, threshold count reaches $0.7122\pm0.0802$ log AUPRC and threshold fraction reaches $0.6812\pm0.1029$, both below top-5\% mean aggregation at $0.8020\pm0.1058$.
Length-only and inverse-length rankings reach only $0.2290\pm0.0052$ and $0.2679\pm0.0078$ log AUPRC, respectively, confirming that log length alone is not a useful triage signal.
The top-20\% recall of threshold count is close to top-tail aggregation, but its lower AUPRC indicates worse ranking across the full review curve.

\begin{table}[t]
\centering
\caption{Simple log-level baselines over five strict log-disjoint seeds. Count/fraction use the validation-selected window threshold.}
\label{tab:simplelog}
\resizebox{\columnwidth}{!}{%
\begin{tabular}{llcc}
\toprule
Scorer & Log score & Log AUPRC & Top-20 recall \\
\midrule
LACT & threshold count & $0.7122{\pm}0.0802$ & $0.6189{\pm}0.0736$ \\
LACT & threshold fraction & $0.6812{\pm}0.1029$ & $0.5849{\pm}0.0640$ \\
LACT & length only & $0.2290{\pm}0.0052$ & $0.1057{\pm}0.0286$ \\
LACT & inverse length & $0.2679{\pm}0.0078$ & $0.2038{\pm}0.0363$ \\
LACT & mean score & $0.7349{\pm}0.1011$ & $0.5774{\pm}0.0527$ \\
LACT & top5 mean & $\mathbf{0.8020{\pm}0.1058}$ & $\mathbf{0.6340{\pm}0.0818}$ \\
\bottomrule
\end{tabular}
}
\end{table}

\subsection{Budgeted Review}
Budgeted triage is the most direct cloud-security use case.
Table~\ref{tab:budget} reports the performance when the cloud queues only the highest-risk logs for human or downstream analysis.
Using LACT top-5\% mean aggregation, reviewing the top 20\% of logs recovers $0.6340\pm0.0818$ of anomalous logs with $0.8000\pm0.1032$ precision, a $3.1547\pm0.4071\times$ lift over random review.
Using top-10\% mean aggregation gives nearly identical top-10\% performance and slightly lower top-20\% recall.
This result is operationally meaningful: even when window-level generalization is moderate, the cloud can prioritize a compact set of risky logs.

\begin{table}[t]
\centering
\caption{Budgeted LACT log review under strict log-disjoint evaluation.}
\label{tab:budget}
\resizebox{\columnwidth}{!}{%
\begin{tabular}{llccc}
\toprule
Scorer and budget & Agg. & Precision & Recall & Lift \\
\midrule
LACT, top 10\% logs & top5 & $0.8952{\pm}0.1405$ & $0.3547{\pm}0.0557$ & $3.5303{\pm}0.5539$ \\
LACT, top 20\% logs & top5 & $0.8000{\pm}0.1032$ & $0.6340{\pm}0.0818$ & $3.1547{\pm}0.4071$ \\
\midrule
LACT, top 10\% logs & top10 & $0.8952{\pm}0.1032$ & $0.3547{\pm}0.0409$ & $3.5303{\pm}0.4071$ \\
LACT, top 20\% logs & top10 & $0.7857{\pm}0.0952$ & $0.6226{\pm}0.0755$ & $3.0984{\pm}0.3756$ \\
\bottomrule
\end{tabular}
}
\end{table}

\subsection{Anomaly-Type Coverage}
Table~\ref{tab:types} reports anomaly-type coverage using the numeric anomaly-type identifiers stored in the local cache.
Because the cache does not include a reliable type-name mapping, we report Type 1--4 rather than assigning semantic names.
Type 3 is consistently the hardest category: LACT window recall is $0.4419\pm0.1549$, and top-20\% log review with top-5\% aggregation covers only $0.3859\pm0.1291$ Type-3 logs.
Type 4 is much easier, with top-20\% log coverage of $0.8500\pm0.1369$ for LACT.
This analysis exposes a concrete limitation for operational triage: overall log AUPRC can look strong while some anomaly categories remain under-covered.

\begin{table}[t]
\centering
\caption{Anomaly-type recall under strict log-disjoint evaluation. Window recall uses validation-selected thresholds; log recall is top-20\% reviewed logs with top-5\% aggregation.}
\label{tab:types}
\footnotesize
\begin{tabular}{lcc}
\toprule
Type & Window recall & Top-20 log recall \\
\midrule
Type 1 & $0.7523{\pm}0.1180$ & $0.7359{\pm}0.1001$ \\
Type 2 & $0.5632{\pm}0.1829$ & $0.4762{\pm}0.1378$ \\
Type 3 & $0.4419{\pm}0.1549$ & $0.3859{\pm}0.1291$ \\
Type 4 & $0.7724{\pm}0.0721$ & $0.8500{\pm}0.1369$ \\
\bottomrule
\end{tabular}
\end{table}

\subsection{Split Difficulty}
\begin{figure*}[t]
\centering
\includegraphics[width=\textwidth]{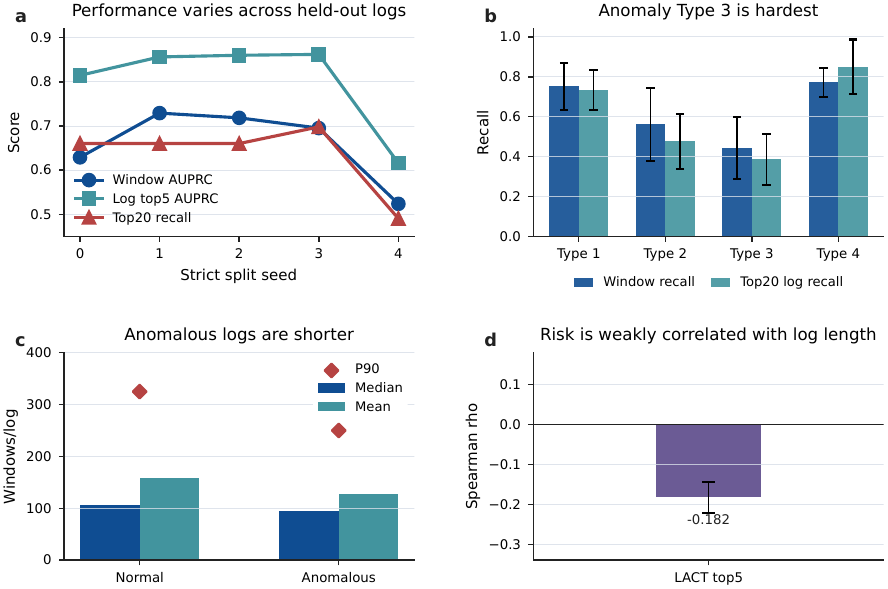}
\caption{Robustness and confounding audits for LACT. (a) Held-out split difficulty across strict log-disjoint seeds. (b) Window and top-20\% log recall by numeric anomaly type. (c) Held-out log-length summaries. (d) Spearman correlation between top-5\% log risk and log length. Error bars in (b) and (d) denote five-seed standard deviation.}
\label{fig:robustness}
\end{figure*}

The five log-disjoint seeds have identical test log counts and identical positive log counts by construction: 209 test logs with 53 positive logs.
Nevertheless, difficulty varies strongly.
Fig.~\ref{fig:robustness} shows that seed 4 is hard even though its positive-window rate is close to seeds 0 and 3.
For seed 4, LACT window AUPRC drops to 0.5238 and log top-5\% AUPRC drops to 0.6161.
The top-20\% review recall also drops to 0.4906.
This argues against reporting a single random split and supports five-seed log-disjoint evaluation.

\subsection{Cloud Throughput}
Table~\ref{tab:throughput} separates end-to-end feature extraction from post-feature cloud scoring.
The current Python/NumPy feature extractor processes 30,000 windows in 15.6482 seconds, or about 1,917 windows per second.
This is the dominant cost and should be optimized in a production streaming implementation.
Once features are materialized, however, LightGBM prediction takes 0.2854 seconds for 30,000 windows, and group aggregation plus top-10 selection takes 0.0136 seconds.
Thus the defensible systems claim is not end-to-end sub-second latency; it is sub-second post-feature cloud scoring and triage for tens of thousands of windows on the local CPU server.
Payload accounting also favors edge feature extraction: raw float32 windows require 33,408 bytes per window, while SeqStat16 float32 features require 5,568 bytes per window, a $6\times$ reduction.
On seed-0 held-out logs this corresponds to a mean 4.87 MB raw-window upload versus 0.81 MB feature upload per log, with p95 payloads of 11.16 MB versus 1.86 MB.
These static values are quantiles over the 209 unique float-array payloads without framing.
The LAN measurements below include a 56-byte request header and compute quantiles over 1,040 post-warm-up requests; excluding the first five warm-up logs from one replay slightly shifts the measured p95 to 11.23/1.87~MB.
We additionally benchmark a real local multi-process scoring service that forks workers, loads the saved LACT model, scores seed-0 held-out log feature slices, and computes top-5\% log risk.
With four worker processes, the service processes 1,045 log jobs containing 152,430 windows in 2.3112 seconds, or 452.1 logs/s and 65,953 windows/s, with 12.68 ms p95 per-log service time.
Eight workers increase throughput to 516.1 logs/s but raise p95 per-log service time to 21.18 ms due to CPU contention, so four workers are the better local operating point.

\begin{table}[t]
\centering
\caption{CPU throughput for the saved seed-0 LACT model. Medians over five runs.}
\label{tab:throughput}
\resizebox{\columnwidth}{!}{%
\begin{tabular}{lccc}
\toprule
Stage & Windows/logs & Seconds & Throughput \\
\midrule
SeqStat16 feature extraction & 30,000 / 205 & 15.6482 & 1,917 windows/s \\
LightGBM window prediction & 30,000 / 205 & 0.2854 & 105,113 windows/s \\
Log aggregation and top-10 queue & 30,000 / 205 & 0.0136 & 2,198,110 windows/s \\
\bottomrule
\end{tabular}
}
\end{table}

\subsection{UAV-Mounted Jetson LAN Prototype}
\begin{figure*}[t]
\centering
\includegraphics[width=\textwidth]{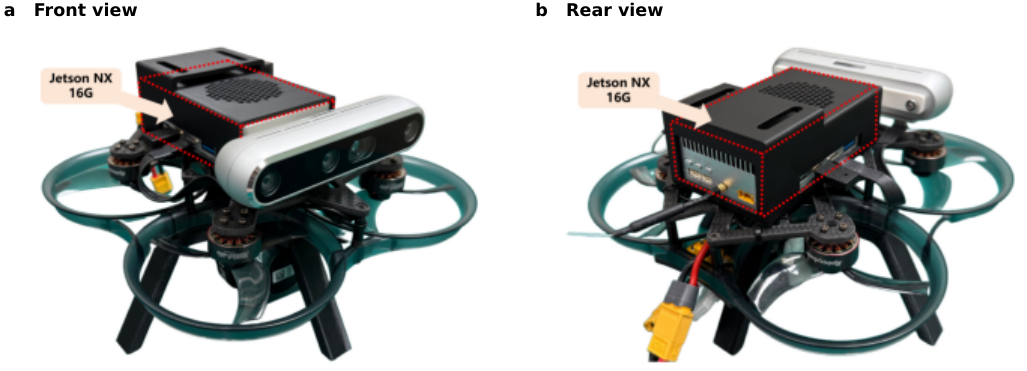}
\caption{Physical UAV--Jetson prototype used for the measured LAN replay. (a) Front and (b) rear views. The red dashed outlines and arrows identify the Jetson Orin NX 16~GB edge computer mounted above the flight frame.}
\label{fig:prototype}
\end{figure*}

The local CPU benchmarks isolate individual stages, whereas deployment also includes edge computation, serialization, wireless transfer, request authentication, and response handling.
We therefore execute the two payload paths in Fig.~\ref{fig:pipeline} from the UAV-mounted Jetson shown in Fig.~\ref{fig:prototype}.
Each mode replays the same 209 strict seed-0 test logs five times; after excluding five warm-up logs, the measurements contain 1,040 complete log requests and 151,926 windows.
All 2,080 measured requests across the two modes are authenticated and scored without failure.
Separate automated protocol tests exercise feature requests, raw-window requests, and authenticated responses; a one-byte payload modification with its stale tag and a duplicate request identifier are both rejected before scoring.
These controlled negative tests verify the implemented parser and connection-local replay rule rather than claiming resistance to every network adversary.

Table~\ref{tab:jetson} reports the measured payload and latency distribution.
Moving SeqStat16 extraction to the Jetson reduces the median and p95 payloads from 3.31/11.23~MB to 0.55/1.87~MB and reduces p95 end-to-end latency from 3,378 to 836~ms.
The feature path spends 272~ms at p95 on Jetson extraction and 539~ms on authenticated request/response transfer, while cloud scoring and aggregation remain at 8.50~ms p95.
In the raw path, cloud feature extraction raises p95 cloud service time to 252~ms and wireless transfer dominates the 3,378~ms p95 end-to-end latency.
The edge-computed features introduce small AArch64/x86 floating-point reduction differences, but log-risk ranking retains 0.999984 Spearman correlation with the offline reference and selects exactly the same 42 logs at the top-20\% review budget; the raw path is numerically equivalent at the reported precision.
During the feature-path run, the Jetson reports 10.9\% mean and 25.0\% p95 CPU utilization, near-zero GPU utilization, and 1.64~GB mean memory use.

\begin{table}[t]
\centering
\caption{Measured UAV-mounted Jetson LAN replay over five repetitions. Payload columns are per flight log.}
\label{tab:jetson}
\resizebox{\columnwidth}{!}{%
\begin{tabular}{lccccc}
\toprule
Payload path & \multicolumn{2}{c}{Payload (MB)} & \multicolumn{2}{c}{End-to-end (ms)} & Cloud p95 \\
 & p50 & p95 & p50 & p95 & (ms) \\
\midrule
Edge features & 0.55 & 1.87 & 240.9 & 836.2 & 8.50 \\
Raw windows & 3.31 & 11.23 & 1,028.0 & 3,378.1 & 252.13 \\
\bottomrule
\end{tabular}
}
\end{table}

\subsection{Trace-Driven Cloud Queue Simulation}
\begin{figure*}[t]
\centering
\includegraphics[width=\textwidth]{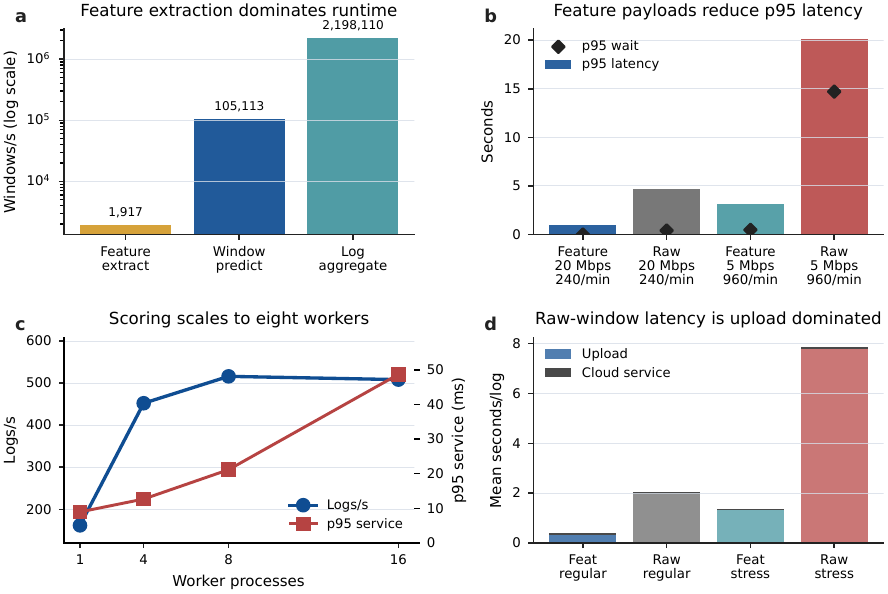}
\caption{Cloud-side systems evidence. (a) Five-run median local throughput by processing stage. (b) Trace-driven p95 latency and queue wait for feature and raw-window payloads. (c) Measured local multi-process throughput and p95 service time. (d) Simulated mean upload time stacked with the measured cloud-service component.}
\label{fig:cloud}
\end{figure*}

The physical replay measures one mounted edge device and one cloud host, but it does not show whether a cloud service can keep up with a larger fleet.
We therefore run a trace-driven queue simulation using the seed-0 held-out log length distribution and the measured feature, prediction, and aggregation service times.
Logs arrive according to a Poisson process, uploads use either raw windows or edge-extracted feature payloads over a 20 Mbps uplink, and cloud workers process logs in FIFO order.
The simulation includes empirical log sizes, measured local service times, and upload bandwidth, but it does not include TLS setup, object-store commit latency, container cold starts, authentication checks, or multi-tenant interference.
We therefore use the 0.93-second p95 result as a trace-driven capacity estimate, not as a production service-level agreement.
Table~\ref{tab:queue} reports p95 end-to-end latency.
With feature payloads and a 20 Mbps uplink, four workers sustain 240 logs/minute with p95 latency below one second and near-zero p95 queue wait.
Under a stress setting with 5 Mbps uplink and 960 logs/minute, feature payloads still remain near 3.17 seconds p95 latency with 16 workers, while raw-window uploads rise to about 20.16 seconds.
This supports an edge-feature/cloud-triage deployment design rather than raw-window upload for high-rate fleets.
This does not replace a production cloud deployment, but it gives a concrete capacity model tied to measured LACT service times and empirical UAV log sizes.
Fig.~\ref{fig:cloud} visualizes the same systems evidence: feature extraction is the bottleneck, edge-feature payloads reduce p95 queue latency relative to raw windows, and local multi-process scoring scales up to the 8-worker point before CPU contention increases p95 service time.

\begin{table}[t]
\centering
\caption{Trace-driven cloud queue simulation using measured LACT service times. Regular rows use 20 Mbps and 20 one-hour repeats; stress rows use 5 Mbps and 10 half-hour repeats.}
\label{tab:queue}
\resizebox{\columnwidth}{!}{%
\begin{tabular}{lccccc}
\toprule
Payload & Mbps & Logs/min & Workers & p95 latency (s) & p95 wait (s) \\
\midrule
Features & 20 & 240 & 4 & 0.9291 & 0.0000 \\
Raw windows & 20 & 240 & 8 & 4.6888 & 0.4064 \\
Features & 5 & 960 & 16 & 3.1720 & 0.4809 \\
Raw windows & 5 & 960 & 16 & 20.1562 & 14.7039 \\
\bottomrule
\end{tabular}
}
\end{table}

\subsection{Negative Calibration Result}
We also tested cloud-batch score transforms including global rank, group rank, robust z-score, rank mixtures, rank boosting, and tail products; validation-selected calibration did not improve the raw LACT scores, so we do not report these transforms as a positive contribution.

\section{Discussion}
The main contribution is a system-level reframing of UAV telemetry anomaly detection as leakage-audited cloud triage.
LACT combines a provenance-scoped protocol audit with strict baselines, raw-sequence controls, feature ablations, uncertainty analysis, log-level ranking, budgeted review, and measured edge-to-cloud replay.
The temporal-statistical scorer is an auditable detector component rather than the primary novelty.
The resulting protocol shows how detector performance, upload cost, review yield, and capacity estimates change under explicit evaluation and trust boundaries.
This framing is relevant to cloud security services that receive fleet telemetry and must prioritize security or reliability investigations under limited review budgets.

The study does not introduce a deep sequence architecture, and the raw-sequence TCN/Inception controls do not constitute an exhaustive comparison with Transformer, graph, or reconstruction models.
The evaluation is single-dataset; the UAV-SEAD cache used here has 1,389 usable groups rather than all 1,396 logs, and exact cache reconstruction depends on documented preprocessing and data-redistribution limits.
The fixed-split finding is restricted to the provenance-recorded historical cache, and five random group splits remain limited for statistical testing.
Subtype imbalance can remain because splitting is stratified by binary anomaly presence rather than every anomaly subtype.
Feature extraction is not optimized, the physical experiment is a single-device LAN replay, and the fleet-scale results remain a trace-driven simulation rather than a deployed multi-tenant service.
The authenticated application protocol does not encrypt feature vectors, which can still reveal flight dynamics, and its request counter resets for a new connection.
Cross-session freshness, TLS, cloud identity management, multi-tenant interference, object-store persistence, active rail-power measurement, and failure recovery remain outside the measured scope.
LACT also performs binary triage rather than anomaly-type isolation or root-cause attribution.

\section{Conclusion}
This paper presented LACT, a leakage-audited cloud triage protocol for UAV state-estimation anomaly logs.
The main empirical finding is that conclusions are protocol-sensitive: a historical local split shares log identifiers across partitions, whereas strict log-disjoint evaluation reveals harder generalization.
Under the strict protocol, LACT's temporal-statistical LightGBM scorer has higher mean AUPRC than the evaluated XGBoost and ExtraTrees variants, is comparable to the strongest compute-capped HGB control, and remains an auditable detector rather than a black-box sequence model.
At the log level, top-tail aggregation reaches about 0.80 AUPRC and recovers about 63\% of anomalous logs within a 20\% review budget.
On the UAV-mounted Jetson, authenticated edge-feature replay preserves the offline review set, reduces p95 payload by $6\times$, and lowers p95 LAN latency from 3.38 to 0.84~seconds relative to raw windows; trace-driven queue simulation separately estimates sub-second p95 latency at 240 logs/minute with four workers.
These results support a reproducible edge-to-cloud evaluation protocol that couples leakage control with operational triage metrics while keeping its deployment claims within the measured scope.

\IEEEtriggeratref{11}
\bibliographystyle{IEEEtran}
\bibliography{refs}

\end{document}